\pdfoutput=1
\PassOptionsToPackage{table,x11names,dvipsnames,xcdraw}{xcolor}
\documentclass[sigconf, screen, nonacm]{acmart}

\usepackage{textcomp}
\usepackage{framed}
\usepackage{multirow}
\usepackage{algorithm}
\usepackage{algpseudocode}
\usepackage{circledsteps}
\usepackage{tabularx}
\usepackage[normalem]{ulem}
\useunder{\uline}{\ul}{}

\newcommand{\eq}{\mathsf{eq}}
\definecolor{rowgray}{gray}{0.95}

\setcopyright{none}
\keywords{zero-knowledge proofs, hardware-software co-design}

\begin{document}

\title{End-to-End Hardware Acceleration of GKR-Based Zero-Knowledge Proofs for Verifiable Inference}
\author{Jianqiao Mo}
\affiliation{
  \institution{New York University \\ Tandon School of Engineering}
  \city{Brooklyn}
  \state{NY}
  \country{USA}
}
\email{jm8782@nyu.edu}
\author{Alhad Daftardar}
\affiliation{
  \institution{New York University \\ Tandon School of Engineering}
  \city{Brooklyn}
  \state{NY}
  \country{USA}
}
\email{ajd9396@nyu.edu}
\author{Gaurav Kuwar}
\affiliation{
  \institution{New York University \\ Tandon School of Engineering}
  \city{Brooklyn}
  \state{NY}
  \country{USA}
}
\email{gk2657@nyu.edu}
\author{Benedikt B{\"u}nz}
\affiliation{
  \institution{New York University \\ Courant Institute}
  \city{New York}
  \state{NY}
  \country{USA}
}
\email{bb@nyu.edu}
\author{Brandon Reagen}
\affiliation{
  \institution{New York University \\ Tandon School of Engineering}
  \city{Brooklyn}
  \state{NY}
  \country{USA}
}
\email{bjr5@nyu.edu}

\begin{abstract}
Zero-knowledge proofs (ZKPs) enable verifiable inference without revealing private model weights, but generating proofs remains orders of magnitude slower than inference.
Provers built on the GKR protocol and SumCheck are widely used for large, layered computations.
Existing SumCheck accelerators take input tables that are fixed before proving begins.
In GKR-based proving, however, key multilinear-extension (MLE) tables combine circuit data with fresh verifier challenges and must be built during proving.
Even with accelerated SumCheck, leaving this construction on the CPU limits the proof-system speedup to 2--3$\times$ in our evaluated workloads.

We present \textit{zkInf}, a hardware-software co-design for end-to-end GKR-based proving of model inference.
zkInf builds the MLE tables on chip for any GKR circuit and integrates all subprotocols required by the inference-proving pipeline on one unified architecture.
Because 256-bit challenges expand low-precision model data into wide field elements, building these tables is bound by off-chip traffic.
Although the table values depend on runtime challenges, their access patterns are fixed by the circuit.
zkInf's compiler exploits this structure: for each part of each layer, it decides whether a challenge-dependent table value is generated on chip, kept on chip for reuse, or streamed from memory.
It cuts these off-chip reads by over 80\% and nearly halves the GKR table-construction time.
In cycle-accurate simulation, a 199mm$^2$ zkInf proves inference of models from CNNs to 13B-parameter transformers over 1,000$\times$ faster end to end than a CPU prover, for example in about one second instead of over 20 minutes for the largest model workload.

\end{abstract}

\maketitle

\begin{figure*}[t]
\centering
\includegraphics[width={0.97\textwidth}]{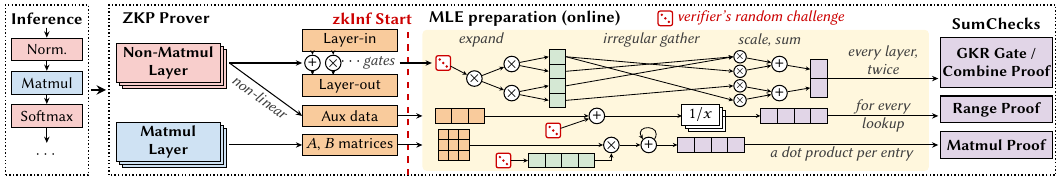} %
\caption{Overview of the zkInf flow. MLE preparation runs online: it starts from the verifier's random
challenge and builds every table with modular multiplications, irregular gathers, and inversions.}
\label{fig:zkinf_steps}
\end{figure*}
\section{Introduction}
\label{sec:introduction}

Zero-knowledge proofs (ZKPs) are becoming increasingly important for privacy-preserving and verifiable computation, with applications ranging from private digital transactions and blockchains to machine-learning services~\cite{hopwood2016zcash, zkml}.
In zero-knowledge machine learning (zkML)~\cite{zkml, zkllm, zkcnn, zhang2025zkvc, flashprove}, for example with large language models (LLMs) delivered as cloud services, the provider (the prover) runs the claimed model on a user's input and returns the output with a proof.
By checking it, the user (the verifier) confirms that the claimed model produced the output, without learning its proprietary weights.

However, generating the proof remains computationally expensive, and prover latency continues to limit practical adoption~\cite{hyperplonk}.
Recent zkML frameworks reduce proving cost through protocol optimizations tailored to ML operators~\cite{zkml, zkllm, zkgpt},
rather than using general proof systems~\cite{groth16, gabizon2019plonk, hyperplonk}.
Even with these advances, proving one 30-token GPT2-Small
inference with zkGPT~\cite{zkgpt} still takes 41.7s on a
CPU (more than 8{,}000$\times$ the inference itself) and OPT-13B takes over 23 minutes.
ZKP protocol complexity complicates matters, and in addition to accelerating all compute kernels, data preparation is costly.
Constructing input tables, called multilinear-extension (MLE) tables, takes 30--49\% of the CPU's proof-system time.
When table preparation is left on the CPU, an accelerator is limited to only 2.0--3.0$\times$ speedup.

Only a few zkML frameworks reach LLM scale.
zkLLM~\cite{zkllm} builds operator-specific protocols such as zkAttn for attention, so new operators may require new protocols. At the other end, zkML~\cite{zkml} compiles the model into one generic ZKP circuit~\cite{halo2} and needs over an hour for GPT-2.
zkInf instead supports zkGPT~\cite{zkgpt} and its predecessor zkCNN~\cite{zkcnn}.
zkGPT adopts a GKR-based framework: it composes a matrix multiplication (Matmul) proof subprotocol~\cite{thaler2013time} for linear
layers, range proofs~\cite{logup, setty2024lasso} for nonlinear and
quantization-related operations, and the
GKR protocol~\cite{goldwasser2015delegating} for arithmetic relations across
layers.
This design sits between operator-specific protocols and costly generic circuits.
zkCNN has a similar GKR-based structure, but proves the nonlinear operations with GKR gates.
All of these components run SumCheck, but each builds its input tables differently, so the hardware must both prepare the tables and run the kernel they share.

\textbf{The proving flow} (\autoref{fig:zkinf_steps}).
In the offline phase, the provider commits to the model weights and publishes the commitment; it does this once and reuses the commitment across queries.
The online phase begins when a query arrives. The provider runs inference and records the intermediate values, including every layer's output, as the \textit{witness}.
Starting from the model output, the prover works backward through the subprotocols above, reducing claims about each layer's output to claims about its input, until a final claim that the verifier checks against the query and the committed weights
(\autoref{subsec:model-to-circuit}).
None of this can be prepared offline: before its SumChecks, each subprotocol builds its MLE tables by combining the witness with the verifier's fresh
challenges, so the tables are built in real time, in every proof.
We focus on online proving and, like prior ZKP accelerators, on the prover side; the verifier only checks a short proof (about 100KB), which costs far less than proving \cite{zkgpt}.

Effective acceleration of this flow faces three challenges.
First, the flow is heterogeneous, yet every kernel must be accelerated. Prior works~\cite{zkphire, nocap, zkspeed2025, batchzk, unizk} target general-purpose proof systems built from a few regular kernels, such as MSM, NTT, hashing, and SumCheck.
End-to-end LLM proving, however, must execute
heterogeneous subprotocols on the same chip, each with distinct
arithmetic, control-flow, and memory-access behaviors.
Some are compute-intensive, whereas others are bound by data movement or table building.

Second, the MLE tables of these subprotocols must be built during proving.
Recent work~\cite{zkspeed2025, zkphire} for example, takes SumCheck input tables that are ready before proving.
Plonkish provers~\cite{li2026megazk} likewise build their witness tables before proving, while that does not carry over to GKR.
In our flow, the input tables that SumCheck consumes, namely the Matmul operand
tables, the GKR gate-layer tables, and the range-proof reciprocal tables, combine the witness with the verifier's challenges; for the GKR tables, this is an irregular gather that follows the circuit's gate list.
Leaving them to software caps the gain at the 2.0--3.0$\times$ above, so they must be prepared on chip, at the pace of SumCheck.

Third, building these tables is bound by memory traffic.
Although quantized LLM values use only 16 bits, combining them with 256-bit random challenges turns every table entry into a wide field element.
This expansion makes even a GPT2-Small proof move over 20GB of data off chip.
Residue Number Systems~\cite{omondi2007RNS}, which fully homomorphic encryption accelerators use for similarly wide arithmetic~\cite{samardzic2021_F1,sharp}, fit poorly here, because our flow needs many modular inversions, which are inefficient in RNS.
The traffic does contain reuse, but a plain cache or prefetcher works poorly on it, because the reuse is many-to-many and about half of
the values are used only once; a plain cache saves only 14--21\% of the GKR table-building time.

Motivated by these challenges, we present \textit{zkInf}, a HW-SW
co-design for end-to-end GKR-based proving of model inference.
zkInf addresses the three challenges as follows.
First, although the subprotocols differ, they map to a few shared kernels: preparing the input MLE tables and then running SumCheck on them. One unified architecture therefore runs every subprotocol on one chip.
Second, zkInf prepares the MLE tables on chip instead of leaving them to software; its GKR table builder is driven by the gate list, so it works for any GKR circuit.
Third, the memory traffic is repetitive and predictable: one value is read by many table entries, and although the values change with every proof, \textit{which} values each entry reads is fixed by the circuit's gate list.
zkInf's compiler exploits this fixed access pattern: for each part of each layer, it decides whether a table value is generated on chip, kept on chip for reuse, or streamed from memory.
This paper makes the following contributions:

\begin{itemize}
    \item We present, to our knowledge, the first HW-SW co-design
    for zero-knowledge proving of ML inference.
    Its 199mm$^2$ chip proves CNNs and LLMs over 1,000$\times$ faster end to end than a CPU, and GPT2-Small in about 7$\times$ its inference time.

    \item We show that accelerating SumCheck alone speeds up the proof system by only 2.0--3.0$\times$, and we remove this limit by building the MLE tables on chip.

    \item We develop a compiler that exploits the fixed access pattern of the GKR gate list; it reduces off-chip reads of challenge-dependent table values by over 80\% and nearly halves the GKR table-building time.

\end{itemize}

\section{Background}
\label{sec:Background}

\subsection{ZKP Proving Backend}
\label{subsec:proving-backend}
A ZKP proving backend combines \emph{(i)} a polynomial-based proof system and
\emph{(ii)} a polynomial commitment scheme (PCS); in our results, ``proof system'' means part \emph{(i)}, i.e., every proving step except commitment and opening. In a GKR-based backend, the computation is written as
a layered arithmetic circuit: each layer is a list of addition and
multiplication gates that reads the previous layer's values. The proof system
turns these gate relations into polynomials over a finite field $\mathbb{F}$ (\autoref{subsec:SumCheck},
\ref{subsec:GKR}). The Fiat-Shamir transform derives the verifier's random
challenges from the proof transcript, so no interaction is
needed~\cite{fiat_shamir}. A challenge is a full 256-bit field element, so every value derived from it is as wide, even though inference values need at most 16 bits. The PCS binds the prover to the model weights and
auxiliary data before the challenges are known; later, the prover opens the
committed polynomials at the challenge points. Following zkGPT, zkInf uses
Hyrax~\cite{hyrax} as PCS. Its main kernel is multi-scalar multiplication
(MSM), which multiplies elliptic-curve points by scalars and sums the products.

\begin{figure*}[t!]
\centerline{\includegraphics[width=2.10\columnwidth]{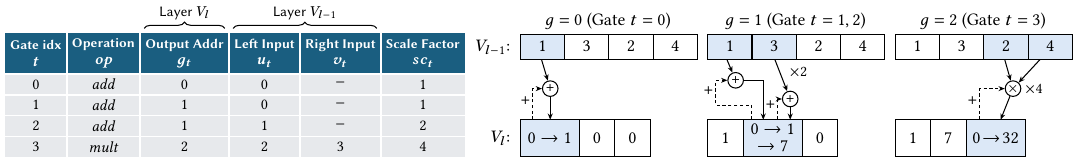}} %
\caption{A toy GKR gate layer: the model's arithmetic operations are represented as gates to be proved.
Left: the gate list. Right: the relation between layers $V_{l-1}$ and $V_{l}$ that the gates define.
Two gates read $u=0$ and write $g=0$ and $g=1$, so the Phase~1 entry for $u=0$ in \autoref{eq:arr1} is $\eq(r_g,0)\cdot 1+\eq(r_g,1)\cdot 1$.}
\label{fig:gkr_example}
\end{figure*}

\subsection{Multilinear Extensions and SumCheck}
\label{subsec:SumCheck}
Consider a vector $V:\{0,1\}^{\mu}\rightarrow\mathbb{F}$ of $2^{\mu}$ values,
indexed by a $\mu$-bit index $b$. Its multilinear extension (MLE) is the
polynomial $\widetilde{V}(x)=\sum_{b\in\{0,1\}^{\mu}}\eq(b,x)V(b)$, where
\[\eq(b,x)=\textstyle\prod_{j=1}^{\mu}\left[b_jx_j+(1-b_j)(1-x_j)\right].\]
It has degree at
most one in each variable and equals $V(b)$ at every Boolean index. The prover
stores only the $2^{\mu}$ values $V(b)$, a flat table that we call an
\emph{MLE table}; evaluating $\widetilde{V}$ at a non-Boolean point $x$ is an
$\eq$-weighted sum over this table.
The $2^{\mu}$ weights $\eq(b,x)$ of a point $x$ are generated by a binary tree~\cite{mo2025mtu}.
SumCheck~\cite{thaler2022proofs} proves a claim
$C=\sum_{b\in\{0,1\}^{\mu}}f(b)$ for a low-degree polynomial $f$ built from
MLEs. Each round checks a partial sum and fixes one variable to a random
challenge. After $\mu$ rounds, the claim reduces to one evaluation
$f(r_1,\ldots,r_\mu)$ at a random point.

\subsection{GKR Gate Proofs}
\label{subsec:GKR}
GKR~\cite{goldwasser2015delegating} proves layered arithmetic circuits with two
gate types, $\mathsf{add}$ and $\mathsf{mult}$. In the circuit model of zkGPT/zkCNN, a gate
$t$ in layer $l$ is one row of the gate list: an output index $g_t$, a scale $sc_t$, and
one input index $u_t$ from layer $l-1$ ($\mathsf{add}$) or two, $u_t,v_t$
($\mathsf{mult}$). Gates that write the same output index accumulate
(\autoref{fig:gkr_example}). Let $V_l$ be the $2^{\mu}$ values of layer $l$ and
$\widetilde{V}_l$ its MLE. GKR writes the gate list as
\begin{multline}
\widetilde{V}_l(g)
=
\sum_{u\in\{0,1\}^{\mu}}
\widetilde{sc}_{a,l}(g,u)\cdot \widetilde{V}_{l-1}(u)
+ \\
\sum_{u,v\in\{0,1\}^{\mu}}
\widetilde{sc}_{m,l}(g,u,v)\cdot
\widetilde{V}_{l-1}(u)\widetilde{V}_{l-1}(v),
\label{eq:gkr-zkgpt}
\end{multline}
where $\widetilde{sc}_{a,l}(g,u)$ is the scale $sc_t$ of the $\mathsf{add}$ gate $t$ from $u$
to $g$ (zero if there is none), and $\widetilde{sc}_{m,l}(g,u,v)$ is
the same for $\mathsf{mult}$ gates.
Checking all $2^{\mu}$ outputs would rerun the layer. Instead, the verifier
checks a \emph{claim}: a value the prover asserts for $\widetilde{V}_l(r_g)$,
where the verifier chooses the point $r_g$ after the prover has fixed the layer values. The verifier computes the first claim from the public output; each later claim comes from the layer above.
Because $\widetilde{V}_l$ is the unique multilinear polynomial through the layer
values, a wrong vector passes with probability at most $\mu/|\mathbb{F}|$
(Schwartz--Zippel~\cite{schwartz1980fast}).

With $g=r_g$, the right side of
\autoref{eq:gkr-zkgpt} becomes
$\widetilde{V}_l(r_g)=\sum_{u}\widetilde{sc}_{a,l}(r_g,u)\,\widetilde{V}_{l-1}(u)
+\sum_{u,v}\widetilde{sc}_{m,l}(r_g,u,v)\,\widetilde{V}_{l-1}(u)\widetilde{V}_{l-1}(v)$
over all Boolean $u,v$. The verifier cannot add up these $2^{2\mu}$ terms, so
GKR proves this sum with SumCheck. The SumCheck ends with claims
$\widetilde{V}_{l-1}(r_u)$ and $\widetilde{V}_{l-1}(r_v)$ on the layer below,
where $r_u,r_v$ are the SumCheck's round challenges. Repeating this reduction layer by layer reaches
the circuit input, which the verifier checks directly (public part) or through
the commitment (committed part).

Evaluating at $r_g$ weights every gate $t$ by
$\eq(r_g,g_t)$, so the random point turns the fixed gate list into
challenge-dependent tables that must be built before SumCheck can begin
(\autoref{subsec:non-matmul-layers}).

\begin{figure*}[t!]
\centerline{\includegraphics[width=2.11\columnwidth]{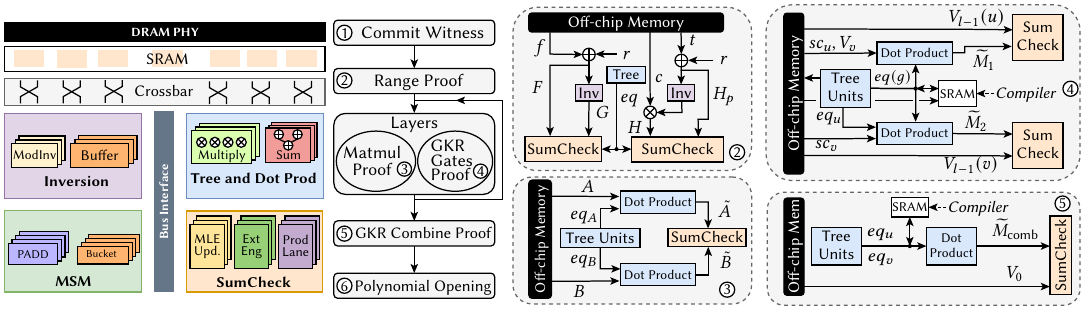}} %
\caption{Left to right: (a) the zkInf architecture; (b) the zkGPT proving flow at the subprotocol level
(zkCNN uses no Matmul or range proof); (c) the dataflow in (b). The dataflows cover the proof
system and omit the MSMs in commitment and opening.}
\label{fig:arch_step_dataflow}
\end{figure*}

\subsection{Matrix Multiplication Proofs}
\label{subsec:matmul}
GKR gates could prove $C=AB$, with $A\in\mathbb{F}^{n\times m}$ and
$B\in\mathbb{F}^{m\times k}$, but would need $\mathcal{O}(nmk)$ gates. zkGPT
therefore uses Thaler13~\cite{thaler2013time}, which needs
$\mathcal{O}(nm+mk)$ work beyond computing the product. For a claim
$\widetilde{C}(r_x,r_y)$ at a row point $r_x$ and a column point $r_y$, a
degree-2 SumCheck proves
$\widetilde{C}(r_x,r_y)=\sum_{w\in\{0,1\}^{\log m}}\widetilde{A}(r_x,w)\,\widetilde{B}(w,r_y)$.
The SumCheck's input MLE tables are
$\widetilde{A}(r_x,w)=\sum_{x}A[x,w]\,\eq(x,r_x)$ and
$\widetilde{B}(w,r_y)=\sum_{y}B[w,y]\,\eq(y,r_y)$ for every Boolean $w$, with $x\in\{0,1\}^{\log n}$ and $y\in\{0,1\}^{\log k}$: each entry
is a dot product of a matrix column or row with an $\eq$ vector.

\subsection{Range Proofs}
\label{subsec:range_proof}
zkGPT proves range and other nonlinear checks with LogUp~\cite{logup},
optimized with Lasso~\cite{setty2024lasso}: the prover shows that every queried
value $f_i$ appears in a table of valid entries $t_j$. LogUp checks, at a random point $X=r$, that $\sum_{i=1}^{N}\frac{1}{X+f_i}=\sum_{j=1}^{T}\frac{c_j}{X+t_j}$, where $c_j$ counts how often $t_j$ is queried. The prover
therefore builds $G_i=1/(r+f_i)$ and $H_j=c_j/(r+t_j)$ and uses SumCheck to
prove that their sums are equal.

\section{Proving Flow and MLE Preparation}
\label{sec:protocol}

\subsection{From Model to ZKP Circuits}
\label{subsec:model-to-circuit}
A model is a sequence of layers; each layer's operations map the previous
layer's output to the next. zkGPT maps each LLM layer to protocol pieces:
arithmetic relations become GKR gate layers (one LLM layer gives several GKR
layers, e.g., Normalize gives three in \autoref{tab:GKR_layer_info}), matrix
multiplications use the Matmul proof, and nonlinear steps use the range proof.
The proof covers zkGPT's 16-bit quantized integer execution of the whole model, including LayerNorm, softmax, and the activation.
LLM optimizations such as RoPE and MoE are not the target of this work and are not yet supported by the zkGPT protocol~\cite{zkgpt}; once such proofs are added to the protocol, they can be added to zkInf's proof flow.
For the VGG models~\cite{vgg} that we evaluate, zkCNN maps every layer to GKR gate layers (convolutions, fully connected layers, and the bit-decomposition checks of ReLU and max pooling), with no Matmul proof or range proof. zkCNN also proposes an FFT-based convolution proof, but its released code proves these $3{\times}3$ convolutions with GKR gates, and we follow it; a convolution could also be proved as a Matmul.
The values produced during
inference, such as layer outputs and the sums and rounded values of Normalize,
are the witnesses; the gates and the range proof constrain these witnesses. Proving runs
backward: the SumCheck of layer $l$ turns the claim on $\widetilde{V}_l$ into a
claim on $\widetilde{V}_{l-1}$, down to layer~0; the claims on layer~0 are merged and opened against the commitment.

A key insight for zkInf is that, once the model, input length, and quantization scheme are
known, the circuit's gate lists are fixed: \textit{which} values each table entry reads is data-oblivious (independent of the
input data and challenges) and can be analyzed offline. What changes online are the witness values and the verifier's challenges. Building the MLE tables that SumCheck consumes
from the witness, the gate lists, and the fresh challenges is what we call
\emph{MLE preparation}.

\subsection{Matmul Layers}
\label{subsec:matmul-layers}
Each Matmul layer $C=AB$ uses Thaler13 (\autoref{subsec:matmul}) and receives a
claim $\widetilde{C}(r_x,r_y)$ from the layer above. Before the SumCheck starts, the prover builds the two MLE tables, $\widetilde{A}(r_x,\cdot)$ and $\widetilde{B}(\cdot,r_y)$.
The SumCheck then ends with claims
$\widetilde{A}(r_x,r_w)$ and $\widetilde{B}(r_w,r_y)$ at the SumCheck challenge $r_w$. A
claim on an activation goes to the layer below; a claim on a weight matrix joins
the GKR Combine Proof (\autoref{subsec:non-matmul-layers}) and the commitment
opening (\autoref{subsec:pcs}).
\textbf{MLE preparation:}
The tables $\widetilde{A}$ and $\widetilde{B}$ depend on fresh challenges through their $\eq$
vectors, so both must be built online, on the
critical path of Matmul proving: one dot product with an $\eq$ vector per table entry.

\subsection{GKR Gate Layers}
\label{subsec:non-matmul-layers}
Once inference has run, the prover holds $V_{l-1}$, $V_l$, and the gate list
of layer $l$ (\autoref{fig:gkr_example}). The verifier picks $r_g$ and asks
for $\widetilde{V}_l(r_g)$. The layer proves this claim with two SumChecks
(\autoref{fig:arch_step_dataflow}, step~4): Phase~1 over the first gate input
$u$, then Phase~2 over the second input $v$. One SumCheck over $(u,v)$ would
need a $2^{2\mu}$-entry table, each phase only $2^{\mu}$.

\textbf{Phase 1 (over $u$).} Written per gate, \autoref{eq:gkr-zkgpt}
at $g=r_g$ is
$\widetilde{V}_l(r_g)=\sum_{u\in\{0,1\}^{\mu}}\widetilde{M}_{1,l}(u)\,\widetilde{V}_{l-1}(u)$
with the Phase~1 table
\begin{equation}
\widetilde{M}_{1,l}(u)=
\sum_{\mathsf{add}\,\&\,\mathsf{mult}\ t:\,u_t=u}\eq(r_g,g_t)\cdot sc_t\cdot V_{l-1}(v_t),
\label{eq:arr1}
\end{equation}
where the sum runs over all $\mathsf{add}$ and $\mathsf{mult}$ gates $t$ whose first input is $u$,
covering both terms of \autoref{eq:gkr-zkgpt}. An $\mathsf{add}$ gate has no second
input $v_t$, so for it the factor $V_{l-1}(v_t)$ is taken as $1$.
\autoref{fig:gkr_example} gives the entry for every $u$.
The $\widetilde{M}_{1,l}$ table must be built for every $u$ before the Phase~1 SumCheck starts. Of the factors in \autoref{eq:arr1}, $sc_t$, $u_t$, $v_t$, and $g_t$
come from the compiled circuit and $V_{l-1}(v_t)$ comes from inference, so they
are known before proving. Each $\eq(r_g,g_t)$ value, in contrast, is
calculated in real time, because $r_g$ arrives from the verifier only during the
proof. To compute the $\eq(r_g,g_t)$ values that an entry needs, the prover must
know, for each $u$, which gates read it and which output indices $g_t$ they
write: the $u$--$g$ relation. Building the table is thus a gather of $\eq$ values along the gate list. After the Phase~1 SumCheck, $u$ is bound to its
round challenge $r_u$, leaving the claim $\widetilde{V}_{l-1}(r_u)$ and a
remaining sum over $v$.

\textbf{Phase 2 (over $v$).}
The remaining sum is
\[\textstyle\sum_{v\in\{0,1\}^{\mu}}\widetilde{M}_{2,l}(v)\,\widetilde{V}_{l-1}(v)=C_2,\]
where $C_2$ is a value the verifier knows from Phase~1. A second SumCheck
proves this sum with the table
\begin{equation}
\widetilde{M}_{2,l}(v)=
\widetilde{V}_{l-1}(r_u)\sum_{t:\,v_t=v}\eq(r_g,g_t)\cdot \eq(r_u,u_t)\cdot sc_t ,
\label{eq:arr2}
\end{equation}
over the $\mathsf{mult}$ gates $t$ whose second input is $v$ ($\mathsf{add}$ gates have no $v$). The $\eq(r_g,g_t)$ values are reused
from Phase~1; the $\eq(r_u,u_t)$ values ($\eq_u$ in \autoref{fig:arch_step_dataflow}) are new and generated online. Phase~2
binds $v=r_v$ and leaves the claim $\widetilde{V}_{l-1}(r_v)$. The verifier
then merges the two claims on $\widetilde{V}_{l-1}$ into one by a random combination, $\alpha\widetilde{V}_{l-1}(r_u)+\beta\widetilde{V}_{l-1}(r_v)$,
so layer $l-1$ starts the same way. In layer $l-1$, the weight of output $g$ is thus a weighted sum of two $\eq$ values, $\eq(g)=\alpha\,\eq(r_u,g)+\beta\,\eq(r_v,g)$.

\textbf{GKR Combine Proof.} Claims on the input layer $V_0$
(from GKR gates that read $V_0$ directly, and from Matmul weights)
accumulate
across layers. The GKR Combine Proof merges these claims into one last SumCheck. The Combine Proof's table $\widetilde{M}_{\mathsf{comb}}$ is built like
\autoref{eq:arr1} without gate scales and is non-zero only where some
gate reads $V_0$.
\textbf{MLE preparation:}
Building the Phase~1 and Phase~2 tables (Equations~\ref{eq:arr1}--\ref{eq:arr2}) costs modular arithmetic for every gate and repeats for every GKR layer. Again, \textit{which} $g_t$ each
$u$ needs is fixed by the compiled circuit, so it can be analyzed offline. The $\eq$ accesses are often scattered, with one value reused by many $u$. The full $\eq$ vector is far too large for on-chip
SRAM (512MB for a $2^{24}$-entry layer of GPT2-Small, against 0.25--4MB of SRAM), and streaming every scattered access from DRAM costs bandwidth in every
layer and both phases. zkInf therefore builds these tables on chip, and its compiler decides, per $u$ (or $v$) range, whether to build $\eq$ values on the fly,
keep them in SRAM, or stream them (\autoref{sec:compiler}).

\subsection{Range Proof}
\label{subsec:range-layers}
Non-linear operations in Normalize,
Softmax, Activation and Matmul Rounding, such as $e^{x}$, are costly to encode as $\mathsf{add}$ and $\mathsf{mult}$
gates. zkGPT turns them into auxiliary vectors proven by the range proof. For example, to
verify $y=\operatorname{round}(e^x)$, the proof checks that $(x,y)$ appears in a
table of valid pairs $(t,\operatorname{round}(e^t))$. The range proof runs
beside the GKR chain: GKR ties each pair to the witness, and the range proof
shows that the pair is in the valid table. After receiving $r$, the prover builds the reciprocal tables $G_i$ and $H_j$ of \autoref{subsec:range_proof}. SumCheck then proves $G_i(r+f_i)=1$ and the equal sums; with the $\eq$ weight these SumChecks are degree~3. The lookup columns are committed and opened with the other
committed data (\autoref{subsec:pcs}).
\textbf{MLE preparation:}
Because $r$ arrives online, building the reciprocal tables $G_i$ and $H_j$ needs modular inversions in bulk across many lookup rows,
a workload unlike the multiply-accumulate style of SumCheck and GKR.

\section{Hardware System}
\label{sec:hardware_system}

\begin{figure}[t!]
\centerline{\includegraphics[width=0.98\columnwidth]{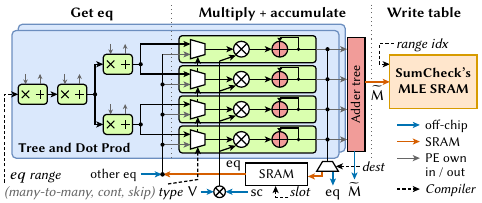}} %
\caption{MLE preparation for a GKR gate or combine layer: a toy example with eight PEs from
\autoref{fig:arch_step_dataflow}. Here four PEs form a tree that builds $\eq$, and the
other four multiply and accumulate. The other half of the tree PEs (stacked behind) builds the other of the two $\eq$ values
that each $\eq(g)$ merges. The compiler gives the $\eq$ range to build, its destination, the range type that
sets the wiring, the SRAM slot of each captured $\eq$ value, and the range of $\widetilde{M}$. In Phase~2, the stored $\eq(g)$ takes the place of $V$.}
\label{fig:mle_prep_uarch}
\end{figure}

\begin{figure}[t!]
\centerline{\includegraphics[width=1.02\columnwidth]{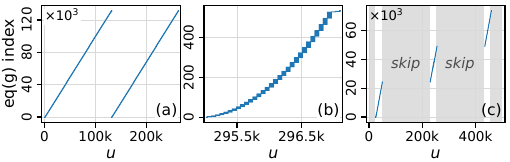}}
\caption{Access patterns of the three range types (GPT2-Small): (a) contiguous, (b) many-to-many, and (c) skip
ranges (shaded) between contiguous runs.}
\label{fig:Memory_access_pattern}
\end{figure}

\autoref{fig:arch_step_dataflow}(a) shows zkInf's four compute units. Each consists of parallel processing elements (PEs); the units share
on-chip SRAM and reach off-chip DRAM through a crossbar. Every step of the proof system (steps 2--5 in
\autoref{fig:arch_step_dataflow}(b)) follows a dataflow: it prepares its MLE tables and then runs SumCheck on
them. The units are shared across these steps: a Tree and Dot Prod unit prepares the tables of the Matmul, GKR gate,
and GKR Combine proofs, an inversion unit prepares those of the range proof, and one SumCheck unit runs every
SumCheck. The steps run one after another, so each unit is sized by its busiest step.

\begin{figure*}[t]
\centerline{\includegraphics[width=0.97\textwidth]{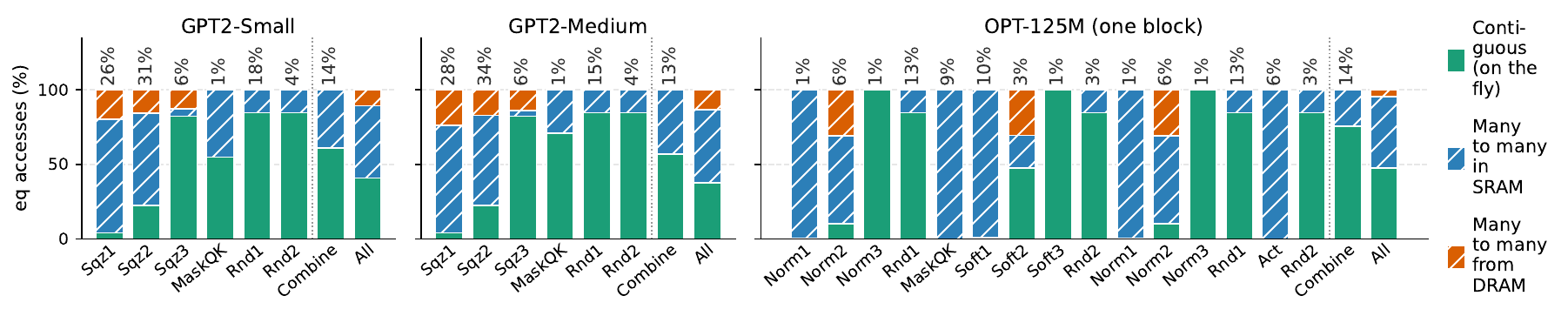}}
\caption{Share of $\eq$ accesses per GKR layer during MLE preparation: contiguous
and many-to-many, split into captured in SRAM and streamed from DRAM.
Numbers above the bars: each layer's share of all $\eq$ accesses.
OPT-125M: one of the repeated blocks; the first block (7\%) is not shown.
Combine: GKR Combine Proof.
}
\label{fig:layer_eq_access}
\end{figure*}
\subsection{GKR Table Preparation}
\label{subsec:gkr-hw}
Each GKR gate layer $l$ runs two phases (\autoref{subsec:non-matmul-layers}). Each phase builds its table,
$\widetilde{M}_{1,l}(u)$ or $\widetilde{M}_{2,l}(v)$, loads $V_{l-1}$, and runs a degree-2 SumCheck. The tables are
built by zkInf's GKR table builder (\autoref{fig:mle_prep_uarch}): the Tree and Dot Prod unit together with a
captured SRAM that keeps $\eq$ values for reuse.
The Tree and Dot Prod unit has
two modes: in \emph{tree mode}, its PEs form a binary tree that generates $\eq$ values, similar to~\cite{zkspeed2025}; in \emph{dot-product mode},
they multiply and accumulate. The builder takes any GKR gate list; the model only sets the
access patterns and unit sizes.

\textbf{Phase 1.} A naive design would generate the full $\eq(g)$ vector, store it in DRAM, and reload the values
that each entry of $\widetilde{M}_{1,l}(u)$ needs. The reloads add DRAM traffic for data that was just generated on chip and
ignore that many $\eq(g)$ values are reused across $u$. The builder instead follows the compiler
(\autoref{sec:compiler}), which splits the $u$ axis into ranges of three types; the type sets the wiring. In a
\emph{contiguous} range (\autoref{fig:Memory_access_pattern}(a)), the $\eq$ indices advance with $u$, so the tree PEs generate the values in order and the
dot-product PEs combine them at once with the streamed gate scales $sc_t$ and $V_{l-1}$ values. In a \emph{many-to-many}
range (\autoref{fig:Memory_access_pattern}(b)), each $u$ reads scattered $\eq$ values that many $u$ share. The compiler cuts such a range into windows. At the start of each window, the tree
PEs write the window's most reused values into the captured SRAM; the remaining values are generated once, written to
DRAM, and streamed back when needed. Since the access pattern is fixed, the compiler also gives the SRAM slot of each
captured value, so the dot-product PEs need no lookup. A \emph{skip} range (\autoref{fig:Memory_access_pattern}(c)) has no gates, and nothing is built. Because
each $\eq(g)$ merges two $\eq$ values, the tree PEs are split into two halves that generate them in parallel. The captured SRAM and the
streamed inputs are double-buffered, so DRAM loads overlap the on-chip work.

\textbf{Phase 2} is similar. The scalar $\widetilde{V}_{l-1}(r_u)$ of \autoref{eq:arr2} remains on-chip. The
tree PEs generate the new $\eq(r_u,u_t)$ values, while the $\eq(g)$ values are reused: Phase~1 also writes them
to DRAM once, and Phase~2 streams them back with the gate scales. Regenerating them with the same tree resources
would reduce throughput while leaving DRAM bandwidth underused.

\textbf{GKR Combine Proof.} The same builder prepares $\widetilde{M}_{\mathsf{comb}}$, which accumulates the $\eq$
values of the claims that the layers leave on $V_0$. The builder forms this table in windows over $V_0$: each window
collects the $\eq$ values of every layer with a claim on it, and ranges without claims are skipped.

\makeatletter\global\@topnum\z@\makeatother%
\begin{table}[t]
\caption{SumCheck Workload Size Over Each Layer.
}
\label{tab:GKR_layer_info}
\resizebox{\columnwidth}{!}{
\setlength{\tabcolsep}{1mm}{
\begin{tabular}{lccc}
\hline
\textbf{Layers} & \textbf{GPT2-Small}                    & \textbf{GPT2-Medium}                   & \textbf{OPT-125M} \\ \hline
Normalize 1         & $2^{16}$, $2^{17}$, $2^{17}$           & $2^{16}$, $2^{17}$, $2^{17}$           & $2^{16}$, $2^{17}$, $2^{17}$ \\
Matmul 1            & $2^{10}$                               & $2^{10}$                               & $2^{10}$ \\
Matmul Rounding     & $2^{19}$                               & $2^{19}$                               & $2^{19}$ \\
Mask QK             & $2^{15}$                               & $2^{15}$                               & $2^{15}$ \\
Softmax             & $2^{16}$, $2^{16}$, $2^{16}$           & $2^{16}$, $2^{17}$, $2^{17}$           & $2^{16}$, $2^{16}$, $2^{16}$ \\
Matmul 2            & $2^{10}$                               & $2^{10}$                               & $2^{10}$ \\
Matmul Rounding     & $2^{17}$                               & $2^{17}$                               & $2^{17}$ \\
Normalize 2         & $2^{16}$, $2^{17}$, $2^{17}$           & $2^{16}$, $2^{17}$, $2^{17}$           & $2^{16}$, $2^{17}$, $2^{17}$ \\
Matmul 3            & $2^{10}$                               & $2^{10}$                               & $2^{10}$ \\
Matmul Rounding     & $2^{19}$                               & $2^{19}$                               & $2^{19}$ \\
Activation          & $2^{20}$, $2^{20}$, $2^{18}$           & $2^{20}$, $2^{20}$, $2^{18}$           & $2^{19}$ \\
Matmul 4            & $2^{12}$                               & $2^{12}$                               & $2^{12}$ \\
Matmul Rounding     & $2^{17}$                               & $2^{17}$                               & $2^{17}$ \\ \hline
Repeat              & $\times 12$                            & $\times 24$                            & $\times 12$ \\ \hline
GKR Combine Proof          & $2^{28}$ ($2^{24}$ non-zero) & $2^{29}$ ($2^{25}$ non-zero) & $2^{28}$ ($2^{24}$ non-zero) \\ \hline
If Squeeze          & $2^{24}$, $2^{24}$, $2^{23}$, $2^{22}$ & $2^{25}$, $2^{25}$, $2^{24}$, $2^{23}$ & - \\ \hline
\end{tabular}
}
}
\end{table}
\subsection{Matmul and Range-Proof Table Preparation}
\label{subsec:matmul-hw}\label{subsec:range-hw}
\textbf{Matmul.} For a Matmul proof, the Tree and Dot Prod unit builds $\widetilde{A}(r_x,\cdot)$ and
$\widetilde{B}(\cdot,r_y)$. In tree mode, it first generates the two $\eq$ vectors
and keeps them in SRAM. It then streams the matrix rows and columns from DRAM and, in dot-product mode, computes one dot product per table
entry. The results are written to the SumCheck unit's MLE SRAM, and SumCheck starts.
zkGPT's software uses a split technique: it builds two half-size $\eq$ tables and merges them in an extra step~\cite{zkgpt}. zkInf's tree PEs emit the final $\eq$ values as a continuous stream, at the same hardware cost, and the stream feeds the dot-product PEs directly, so table building forms one pipeline with the kernels before and after it. zkInf therefore does not use the split. The same holds for the scattered $\eq(g)$ reads of a GKR layer (\autoref{subsec:gkr-hw}): computing a value on demand from the two halves would add a multiplication to every access, whereas a captured value is read from SRAM.

\textbf{Range proof.} After receiving $r$, the prover adds $r$ to each $f_i$ and $t_j$ ($F$ and $H_p$ in
\autoref{fig:arch_step_dataflow}) and inverts the sums to obtain the reciprocal tables. zkInf uses a batched modular
inversion unit (adapted from~\cite{zkspeed2025}): it multiplies the entries of a batch, inverts the product once, and
recovers the individual inverses with multiplications, producing one inverse per cycle after a fixed start-up delay.
The $\eq$ table of these SumChecks comes from the Tree and Dot Prod unit in tree mode. The tables are large, so they are built in segments that fit the SumCheck unit's MLE SRAM. Each segment enters
round~1 of SumCheck as soon as it is built and is also written to DRAM for the later SumCheck rounds.

\subsection{SumCheck and MSM Units}
\label{subsec:sumcheck-unit}\label{subsec:pcs}
\textbf{SumCheck unit.} The SumCheck unit~\cite{zkphire} consists of PEs with three components: an MLE update unit, an extension engine, and a product lane for evaluating low-degree polynomial products.
A SumCheck's round~1 reads every table entry once, so it is fused with MLE preparation. A table is built in pieces that fit the MLE SRAM (a range or window of a GKR layer,
or a segment of a range-proof table), and round~1 runs on each piece while it is on chip. Each later round streams the
current tables from DRAM, folds adjacent entries with the round challenge, and halves them; once a table fits the MLE
SRAM, as small Matmul tables do from the start, the remaining rounds stay on chip.

zkInf extends the unit to exploit sparsity. Many GKR
tables are zero over large index ranges, for example gate layers that read only part of the previous layer, and the GKR Combine Proof table. The compiler emits the non-zero
ranges (the gaps between its skip ranges), and the unit loads, evaluates, and folds only the entries in those ranges (zero entries add nothing and fold to zero). Since the
ranges halve every round, the work follows the number of non-zero entries
rather than the domain size.

\textbf{MSM unit.} The Hyrax commitment scheme~\cite{hyrax} reshapes an $N$-point commitment into a
$\sqrt{N}\times\sqrt{N}$ matrix of row-wise commitments, allowing the same
$\sqrt{N}$ elliptic-curve points to be reused across rows. zkInf stores these
points on chip (roughly 0.5MB for GPT2-Medium), avoiding repeated off-chip accesses required
by prior MSM accelerators~\cite{szkp, pipezk, zkspeed2025, zkphire}. Polynomial
openings instead use vector-style commitments~\cite{hyperplonk} of up to $8\sqrt{N}$ points for GPT2-Small and GPT2-Medium
(less than 5MB on chip); the largest models need more points, which are streamed from DRAM. We support both forms with
Pippenger-based MSM PEs~\cite{zkspeed2025, pippenger} using 8-bit
windows. The dot products of the opening run on the Tree and Dot Prod unit in dot-product mode.

Some commitments contain many repeated scalars. zkInf tags equal scalars and
uses the existing Pippenger bucket logic~\cite{szkp, priormsm, pipezk} to combine
their points before MSM; for example, a 2048-point MSM with only 128 unique scalars becomes a 128-point MSM,
nearly a $16\times$ reduction in computation. Single-point commitments, where Pippenger's bucket and window
overheads are not justified, reuse the point-addition hardware with double-and-add, and pairwise folding batches
its $N/2$ independent two-point MSMs across the available PEs.

\section{Compiler for GKR Table Preparation}
\label{sec:compiler}

\subsection{Access Patterns and Range Types}
\label{subsec:gate-pattern}
The GKR table builder is driven by zkInf's compiler. Its
inputs are the gate list of each layer and phase, the captured-SRAM size, and a window size. It assigns each $u$ (or
$v$) range a type and picks the $\eq$ values to keep on chip. The access pattern depends only on the circuit, not on
the witness or the verifier's challenges. The analysis is therefore exact rather than profiled. For a given chip,
it runs once per model and input length, and every proof reuses its output.

\autoref{fig:Memory_access_pattern} shows representative Phase~1 access patterns. The
x-axis is the table index $u$ being built, and the y-axis is the index $g_t$ of the $\eq$
value it reads (in Phase~2, $v$ and the index $u_t$ of $\eq(r_u,u_t)$). The compiler sorts each range into one of the three types of \autoref{subsec:gkr-hw}.
(1) \emph{Skip}: no gate reads this $u$. Its entry is zero, and the SumCheck unit skips it.
(2) \emph{Contiguous}: each $u$ reads one or two $\eq$ values, and their indices
advance with $u$ at a fixed offset, as in rounding layers.
(3) \emph{Many-to-many}: all other ranges. One $u$ reads $\eq$ values scattered over a wide range, and many
$u$ reuse the same values. Short contiguous
runs inside a many-to-many region are absorbed into it to avoid frequent switching.
The type sets where each $\eq$ value comes from: values of contiguous ranges are generated on the fly; in
many-to-many ranges, the most reused values are kept in the captured SRAM and the rest are streamed from DRAM. The
compiler's output gives the type, start, and length of each range and, for each window, its captured values and their SRAM slots; the table
builder reads it from DRAM and sets its wiring accordingly.

\begin{figure}[t!]
\centerline{\includegraphics[width=\columnwidth]{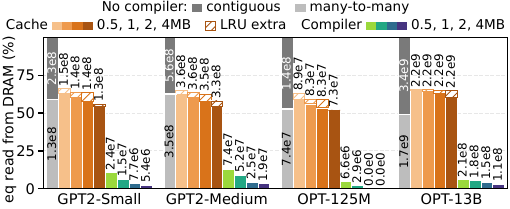}}
\caption{Share of $\eq$ accesses read from DRAM.
Cache: solid =
optimal (Belady) replacement, hatched = extra misses with LRU;
labels are LRU word counts.}
\label{fig:cache_compare}
\end{figure}
\begin{figure}[t!]
\centerline{\includegraphics[width=\columnwidth]{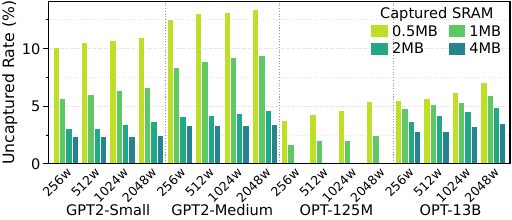}}
\caption{Uncaptured $\eq$ access rate with compiler-managed reuse,
varying the sliding-window width and SRAM capacity.}
\label{fig:uncaptured_rate}
\end{figure}
\autoref{fig:layer_eq_access} quantifies these
range types per GKR layer, with a 0.5MB captured SRAM and a 1024-entry sliding window. GPT-2's layers are squeezed into Sqz1--3 and MaskQK (\autoref{sec:methdology}), and the Matmul Rounding layers are grouped into Rnd1 (large) and Rnd2 (small).
As in \autoref{fig:cache_compare}, many-to-many accesses make up 49--62\% of all $\eq$ accesses across the three models shown and OPT-13B, and they dominate
the largest layers: normalization, softmax, masking, and activation, whereas rounding layers are mostly
contiguous. A design that only generates the contiguous ranges on the fly must still stream all many-to-many accesses from
DRAM.
With the compiler,
43--49\% of all accesses are served from the captured SRAM and 5--13\% are streamed.
Scaling to OPT-13B barely changes these shares.

\subsection{Capturing Reuse}
\label{subsec:capture}
For many-to-many ranges, the compiler decides which $\eq$ values to capture. Capturing all of them is infeasible,
because the $\eq$ vector of a layer can be far larger than the captured SRAM; capturing too few leaves the table
builder waiting on DRAM. The compiler therefore cuts each range into sliding windows over $u$ (or $v$) and counts how
often each $\eq$ value is used within a window. The most used values are assigned to the captured SRAM until it is
full, and the rest are marked as streamed.

\begin{figure*}[t!]
\begin{minipage}[t]{\columnwidth}
\centerline{\includegraphics[width=1\columnwidth]{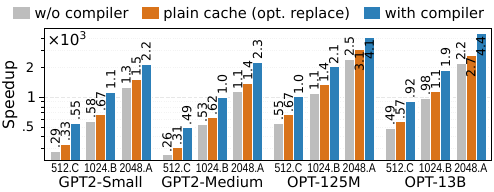}}
\caption{Speedup of GKR MLE preparation over the CPU.}
\label{fig:gkr_prep_speedup_cache}
\end{minipage}\hfill
\begin{minipage}[t]{\columnwidth}
\centerline{\includegraphics[width=1\columnwidth]{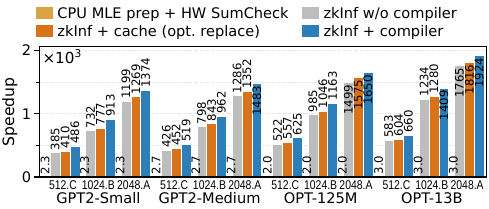}}
\caption{Proof-system speedup over the CPU baseline.}
\label{fig:proof_part_speedup_compiler}
\end{minipage}
\end{figure*}
To quantify this effect, we define the \emph{uncaptured rate} as the number of
$\eq$ values that must be streamed from DRAM divided by the total number
of $\eq$ accesses. This section counts DRAM reads; \autoref{sec:evaluation} reports the proving time.
Without the compiler, the hardware cannot tell which ranges follow a simple pattern. It
therefore builds the full $\eq$ vector, stores it in DRAM, and streams every $\eq$ value back, an uncaptured
rate of 100\%. The compiler removes this traffic in two steps. First, it detects the contiguous ranges and generates them on the fly (``contiguous ranges only''). Second, in the
many-to-many ranges, it keeps the most reused $\eq$ values in the captured SRAM.

\autoref{fig:cache_compare} shows both steps. In its no-compiler bars, the light part (many-to-many ranges) is what remains when the contiguous ranges are generated on the fly. With many-to-many window capture (1024-entry windows) and only 0.5MB of captured
SRAM (1MB when double-buffered), the uncaptured rate drops to 4.7--13.2\%. For every model, this is at least an
86\% reduction over no compiler; averaged across the four models of \autoref{fig:cache_compare}, it is still an 85\% reduction over contiguous
ranges only. With more captured SRAM, the compiler almost eliminates uncaptured accesses
for OPT-125M, because its layers are small: unlike GPT-2's, they are not merged by zkGPT's squeeze optimization into a few large layers
(\autoref{tab:GKR_layer_info}), so at 4MB the whole $\eq$ vector of most layers fits in the captured SRAM. The
unsqueezed layers also keep more regular access patterns.
OPT-13B has the same layers per block and also stays low (6.2\% at 0.5MB), but it falls only to 3.2\% at 4MB, because its second normalization and softmax layers keep streaming.

\autoref{fig:uncaptured_rate} sweeps compiler's two knobs: the captured-SRAM size and sliding-window
size. A larger SRAM keeps more reused values on chip. A narrower window isolates reuse more precisely but adds window
switches. The uncaptured rate drops in both directions, and growing the SRAM helps more than shrinking the window:
the limit is how much reuse the hardware can keep on chip.

\textbf{Compiler versus cache.} A plain cache cannot replace the compiler. \autoref{fig:cache_compare} replaces the captured
SRAM with a cache of the same area and replays the same $\eq$ accesses in a cache simulator~\cite{libcachesim}. Without the compiler, the cache cannot
tell contiguous ranges from many-to-many ones, so it sees every access. About half of the $\eq$ values are used only once, and a
cache must read each of them from DRAM. Even with optimal replacement~\cite{belady1966}, the cache still reads 52--65\% of $\eq$
accesses from DRAM at 0.5--4MB (52--66\% with least-recently-used (LRU) replacement), while the compiler reads 0--13\%.
A prefetcher does not change this: it can hide miss latency, but it cannot read fewer values from DRAM than
optimal replacement.

\section{Methodology}
\label{sec:methdology}

\textbf{Workloads.}
The LLM/CNN workloads come from zkGPT~\cite{zkgpt} and zkCNN~\cite{zkcnn}. Each LLM proof covers one prefill pass over the input tokens, so no KV cache or token-by-token decoding is involved. All LLM evaluations use a 30-token input sequence by default (as in~\cite{zkgpt}).
Following zkGPT, the proof circuit takes the input embedding matrix as public input,
so the token-embedding lookup is not part of the proof; we still report each model by its standard parameter
count.

We focus on GPT2-Small and scale to larger LLMs and to two CNNs, each proving one CIFAR-10 image (as in~\cite{zkcnn}). Table~\ref{tab:GKR_layer_info} summarizes the SumCheck workload sizes of the
GKR-gate and Matmul proofs for three LLMs, corresponding to Steps 3--5 in
\autoref{fig:arch_step_dataflow}. The workloads range from small Matmul checks
to large activation and combine checks. For the GPT-2 models,
zkGPT's squeeze optimization reduces GKR depth by merging layers (except Matmul and Matmul Rounding) into
the first four GKR layers (``If
Squeeze'' row); the OPT models are not squeezed.
Every stage is simulated on the model's own trace or MSM dump. For the LLMs larger than GPT2-Medium, the GKR gate layers come from a run with two transformer blocks, since the blocks repeat the same circuit; tested on GPT2-Medium, this matches the full simulation within 0.1\%.

\textbf{CPU baseline.} Our CPU baseline runs zkGPT with 32 threads, for both the GKR prover and the commitments, on an AMD EPYC 7502 CPU (296mm$^2$) in a server with 503GB of RAM~\cite{cpu_amd3}.
Both zkInf and the baseline use the BLS12-381 elliptic curve, as in prior work~\cite{zkspeed2025, zkphire}: zkGPT's default BN254 curve offers lower security~\cite{barbulescu2019updating}, and since hardware is hard to change after fabrication, we target the higher security of BLS12-381.
Besides the curve, we make two changes to zkGPT's code base that leave the proof unchanged: a compact weight store, so that the larger models fit in RAM, and an optimized MSM bucket-table routine. The opening skips zero witness entries on both zkInf and the baseline.
The CNN baseline is zkCNN's prover, which we parallelized to 32 threads. zkCNN commits the weights online together with the input, and we count this commitment on both sides.

OPT-13B still exceeds the server's memory. Each SumCheck round folds the previous round's MLE table into one of half the size, and storing every folded table of its GKR Combine SumCheck would need over 1.1TB of RAM. For OPT-6.7B and OPT-13B, the prover therefore recomputes the first two folded tables from the input table instead of storing them (fold recompute, $K=2$), again without changing the proof. OPT-6.7B also fits at $K=0$; we run it at $K=2$ as a sanity check. zkInf's model applies the same $K$; all other runs use $K=0$.
We report two times for both zkInf and the baseline: the \emph{proof system} covers the Matmul, GKR gate, GKR Combine, and range proofs, including their table preparation, and \emph{end to end} adds the online commitments and openings.
The LLM weights are committed offline.

\textbf{Hardware model.} We combine cycle-level performance models with HLS-based area modeling, following prior work~\cite{haac, szkp, zkspeed2025, zkphire}. We use Catapult HLS 2025 targeting an ASIC flow to generate RTL for the core modules, verify it and plug its cycle counts and pipeline depths into the performance models of the SumCheck, MSM, and Tree and Dot Prod units; the modular multiplier has 20 pipeline stages.
For logic synthesis, we use Synopsys Design Compiler at 1GHz, with TSMC 22nm for the SumCheck, Tree and Dot Prod, and inversion units and 12nm for the MSM unit. To match prior work, we scale logic to 7nm, which reduces area by 3.6$\times$ from 22nm~\cite{zkphire,22nm_TSMC_web,16nm_TSMC_paper,7nm_TSMC_paper} and by 1.8$\times$ from 12nm~\cite{7nm_TSMC_paper,szkp,haac}. Memory is modeled with SRAM compilers at the same nodes.
We account for memory PHY overheads~\cite{nocap, osiris,hbm2, samardzic2021_F1}, assuming 14.9mm\textsuperscript{2} per HBM2 PHY and 29.6mm\textsuperscript{2} per HBM3 PHY~\cite{hbm3,zkphire}. %

\textbf{Design space.} We sweep the off-chip bandwidth, the captured SRAM size, the Tree and Dot Prod multipliers, the SumCheck PEs with their MLE SRAM, the MSM PEs, and the inversion units: over 100k designs in total, evaluated on GPT2-Small with 30 tokens.
In each bandwidth tier, we pick the fastest design on the global Pareto front within 200mm$^2$, roughly a CPU-class die area: designs C, B, and A at 512, 1024, and 2048GB/s (\autoref{fig:pareto-gpt2-small}). The same three designs run every model.

\section{zkInf Evaluation}
\label{sec:evaluation}
We first evaluate what the compiler adds to the proof system (\autoref{subsec:proof-compiler}), then how the proof system scales with compute, bandwidth, and input length (\autoref{subsec:scaling}), and finally the end-to-end result with commitments and openings (\autoref{subsec:e2e}).

\subsection{Proof System with Compiler Optimization}
\label{subsec:proof-compiler}

We measure how the compiler's cut in DRAM traffic translates into proof-system speedup (\autoref{sec:methdology}).
The compiler changes how the SumCheck input MLEs of the GKR gate
layers and the GKR Combine layer are prepared before the first SumCheck round;
the SumCheck rounds themselves, the range proof, and the Matmul proofs run
identically with and without it. We therefore report its effect at two levels:
the MLE-preparation stage (\autoref{fig:gkr_prep_speedup_cache}) and the whole
proof system (\autoref{fig:proof_part_speedup_compiler}). Each figure compares
the speedup over the CPU baseline for three designs: without the
compiler, with a plain cache in place of the compiler, and with the compiler.
For each bandwidth tier, we use design C, B, or A (\autoref{fig:pareto-gpt2-small}).
\autoref{fig:proof_part_speedup_compiler} further explores the case where MLE preparation is left to the CPU and only SumCheck runs on zkInf: the speedup is just 2.0--3.0$\times$, because CPU-side MLE preparation then dominates the proof time.

\begin{figure}[t!]
\centerline{\includegraphics[width=1\columnwidth]{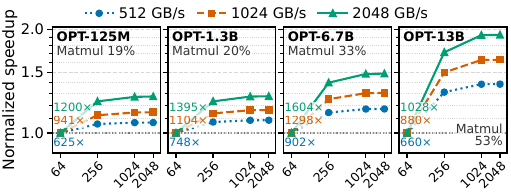}}
\caption{Proof-system speedup versus the number of modular multipliers for the OPT family.
Colored numbers: speedup at 64 multipliers.
Matmul: share of proof time in Matmul proofs at 64 multipliers and 2048GB/s.}
\label{fig:proof_speedup_modmul_num}
\end{figure}
Without the compiler, zkInf builds the full $\eq$ vector and streams every $\eq$ value back from DRAM
(\autoref{subsec:capture}). The plain-cache design keeps this
flow but places a cache of the same area as the captured SRAM (tags included,
optimal replacement) in front of DRAM; it is the dynamic alternative to the
compiler's ahead-of-time placement evaluated in \autoref{fig:cache_compare}.

As in \autoref{fig:gkr_prep_speedup_cache}, on the MLE-preparation stage, the compiler speeds up zkInf by 88\% on average over no compiler,
cutting the preparation time by 47\%.
The plain cache saves only
14--21\% of the preparation time: it removes about 40\% of the $\eq$ reads, but
every $\eq$ value still enters the chip from DRAM at least once, and the $sc_t$
and $V$ operands are streamed either way. The compiler's gain is smaller at
2048GB/s for the two smallest models: with more bandwidth per compute unit, the preparation stage is less
DRAM-bound, so the removed DRAM traffic saves less time, while building the
captured $\eq$ values on chip costs the same.

\autoref{fig:proof_part_speedup_compiler} shows the effect on the whole
proof system. Since the range proof and the Matmul proofs are unchanged, the
compiler provides an additional 20.2\% speedup over no compiler and 13.7\% over the plain cache (512GB/s, averaged across the four models), which
by itself adds only 3--7\%. The gain is smallest for OPT-13B, whose range proof and Matmul proofs take a larger share of zkInf's proof time.
The compiler is not specific to LLMs: on VGG11 and VGG16, whose proofs consist of GKR gate layers and GKR combine, it speeds up the proof system by up to 96\% over no compiler. The gain is larger than on the LLMs because no range proof or Matmul proof dilutes it.

\begin{figure}[t!]
\centerline{\includegraphics[width=1\columnwidth]{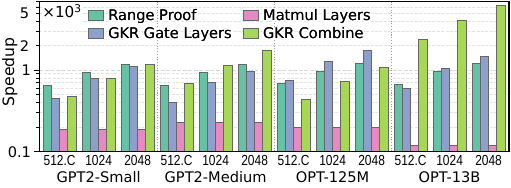}}
\caption{Per-kernel proof-system speedup over the CPU.
Bars use design C hardware; only the bandwidth changes.}
\label{fig:speedup_on_steps_proof_system}
\end{figure}
The runtime gain is smaller than the cut in uncaptured $\eq$ accesses
(\autoref{fig:cache_compare}, \ref{fig:uncaptured_rate}) because the $\eq$ values are only about a
quarter of the DRAM traffic of GKR proving: each $\eq$ access also streams its gate scale $sc_t$ and $V$ operand, and the
later SumCheck rounds stream the MLEs, neither of which the compiler changes. GKR proving stays DRAM-bound at all
three bandwidths, so the saving is bounded by this share.

This confirms that the memory system, not only the arithmetic datapath, sets the proof-system speedup: the compiler is a necessary part of the co-design, not an optional pass. All later results enable it.

\makeatletter\global\@topnum\z@\makeatother%
\begin{figure}[t] %
\centerline{\includegraphics[width=1\columnwidth]{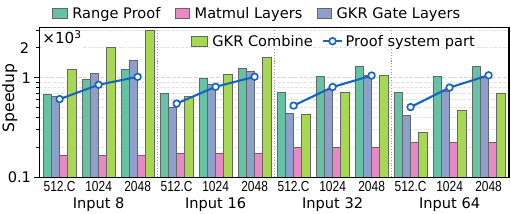}}
\caption{Proof-system speedup over the CPU for GPT2-S vs. input length, on design C hardware at three bandwidths.}
\label{fig:speedup_on_steps_proof_system_sweep_token}
\end{figure}
\subsection{Compute, Bandwidth, and Input Scaling}
\label{subsec:scaling}

Based on design C (\autoref{fig:pareto-gpt2-small}),
we sweep the number of modular multipliers and the DRAM bandwidth to study how zkInf scales.

As shown in \autoref{fig:proof_speedup_modmul_num}, speedup improves when the
number of modular multipliers is increased at the low end, but the gain starts
to flatten once the design reaches roughly 256 multipliers. How much a model gains beyond that point follows the share of its proof time spent in Matmul proofs, since Matmul work grows with the weight count while the other stages grow with the activations. OPT-125M and OPT-1.3B level off at 1.28$\times$ (2048GB/s): OPT-1.3B gains no more than OPT-125M because its range proof, which extra multipliers do not speed up, takes 42\% of its proof time. OPT-6.7B and OPT-13B keep gaining up to 1024 multipliers, because their Matmul proofs are large enough to keep the dot-product PEs busy. In contrast,
increasing DRAM bandwidth continues to improve performance even beyond that
point.

The saturation follows the workload. Extra multipliers help only where uncaptured $\eq$ values are generated (tree mode) and in the dot products of Matmul MLE preparation and the GKR many-to-many windows (dot-product mode), many of which are short. Beyond a moderate arithmetic throughput, the small models wait on streamed $\widetilde{A}$, $\widetilde{B}$, $sc_t$, and $V$ values, so their bottleneck shifts from arithmetic to data supply; only the large Matmuls of OPT-6.7B and OPT-13B still use more multipliers.

To better understand where the system-level speedup comes from, we further break
the proof system into its major components in
\autoref{fig:speedup_on_steps_proof_system}. To isolate the effect of bandwidth, we keep design C's hardware fixed and raise only the DRAM bandwidth.

\makeatletter\global\@topnum\z@\makeatother%
\begin{figure}[t] %
\centerline{\includegraphics[width=1\columnwidth]{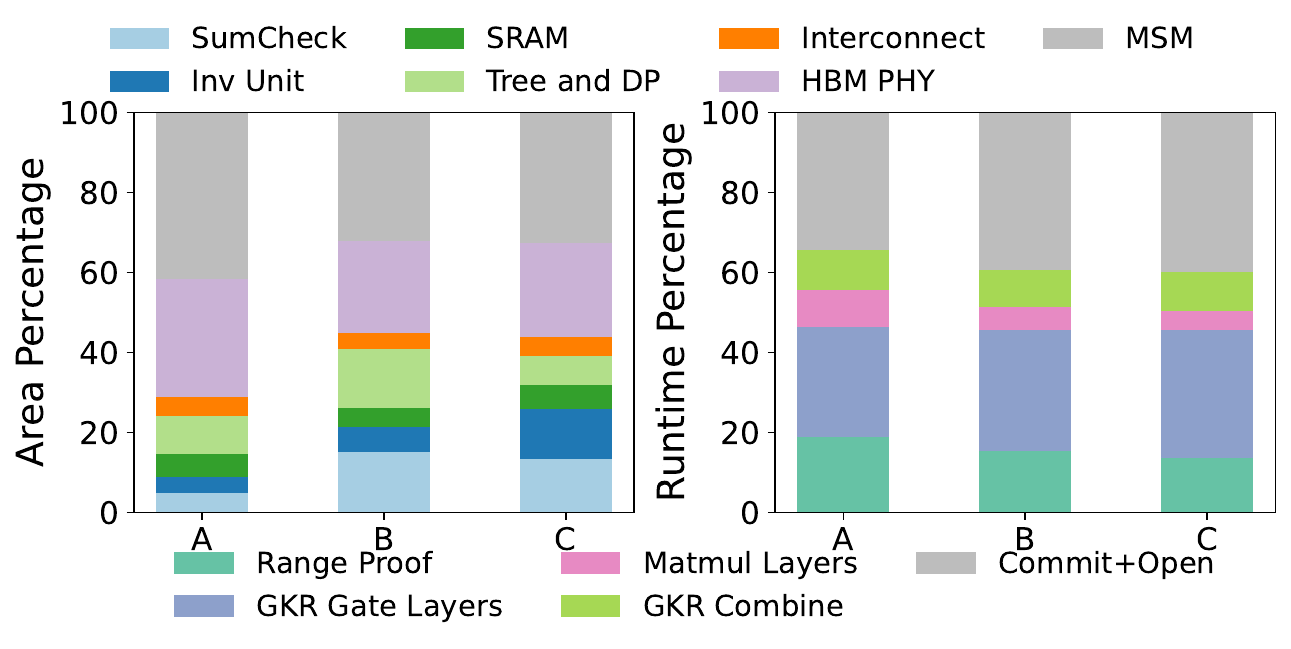}}
\caption{Area (left) and end-to-end runtime (right) breakdown of designs A / B / C.}
\label{fig:area_latency_breakdown}
\end{figure}
The most prominent result is that
the Matmul proof generally shows lower acceleration than the GKR-related and
range-proof components. The main reason is workload size. As shown in
\autoref{tab:GKR_layer_info}, a typical Matmul SumCheck has an effective size of
only $2^{10}$ to $2^{12}$ in one dimension, which is substantially smaller than
the dominant GKR layers and the final GKR Combine Proof.

This smaller size reduces the available hardware parallelism. The CPU baseline is also stronger here: on a server, it trades computation for storage and replaces modular multiplications with lookups in a precomputed table, which does not fit on a chip.
A table holds the product of each $\eq$ value with every possible 16-bit weight, so the
weight-side Matmul table is built with lookups and additions only.
For OPT-13B the Matmul bar is the lowest because design C's 64 dot-product multipliers become the bottleneck for its larger Matmuls (\autoref{fig:proof_speedup_modmul_num}).
Across input lengths from 8 to 64 tokens, the proof-system speedup stays nearly flat (\autoref{fig:speedup_on_steps_proof_system_sweep_token}).
Due to limited resources, we stop at 64 tokens; the trend is already clear.

\begin{figure*}[t!]
\centerline{\includegraphics[width=1\textwidth]{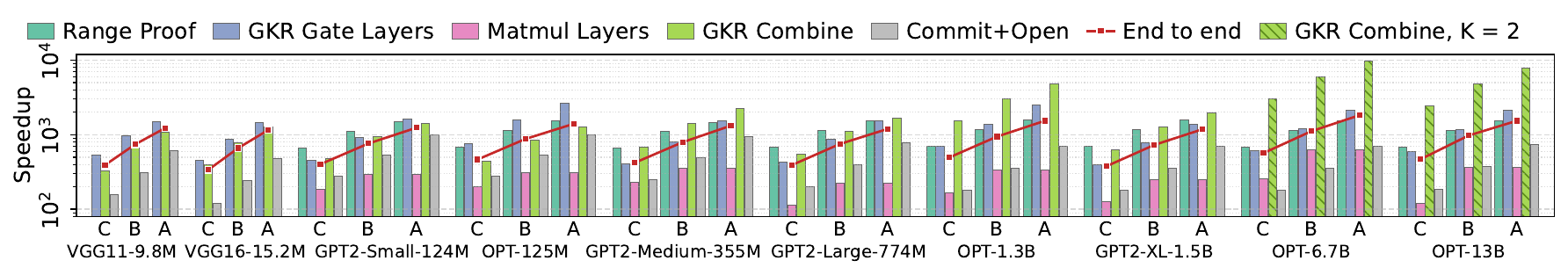}}
\caption{Speedup over the CPU baseline versus model size.
Hatched bars: GKR Combine with fold recompute $K=2$ (\autoref{sec:methdology}).}
\label{fig:speedup_on_steps_sweep_model}
\end{figure*}
\subsection{End-to-end ZKP Analysis}
\label{subsec:e2e}

We now include the MSM unit needed for commitments and openings to
evaluate end-to-end ZKP latency; we retain Hyrax for direct comparison
to zkGPT.

\begin{figure}[t!]
\centerline{\includegraphics[width=1.08\columnwidth]{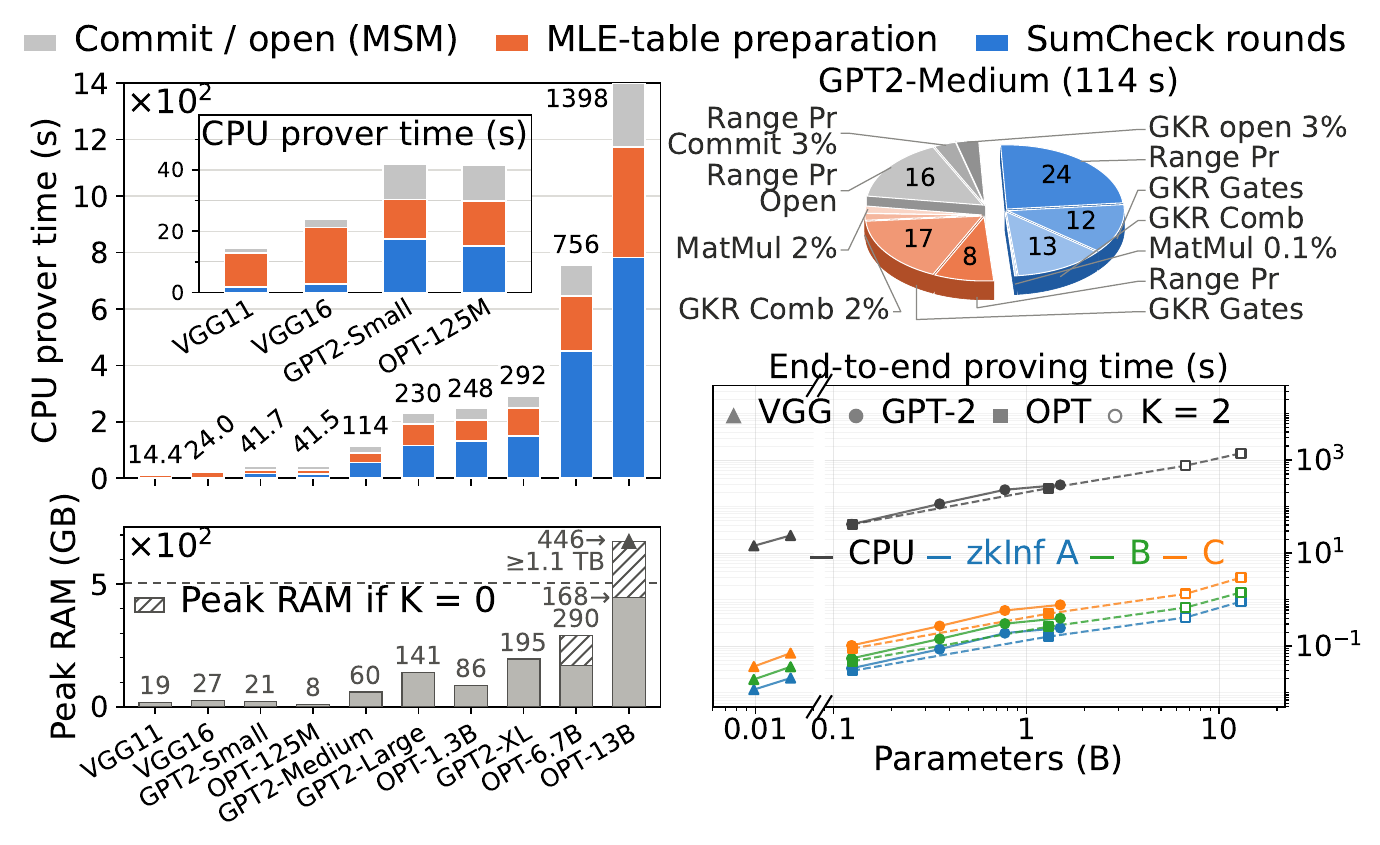}}
\caption{CPU end-to-end proving cost.
Upper left and right: CPU end-to-end proving time and GPT2-M breakdown.
Lower left: peak RAM; hatched: without fold recompute (\autoref{sec:methdology});
dashed: our server RAM.
Lower right: end-to-end time vs. model size;
hollow markers: fold recompute $K=2$.}
\label{fig:software-time}
\end{figure}

We sweep the design space of \autoref{sec:methdology} to obtain Pareto-optimal designs
for each bandwidth and then construct a global Pareto frontier across all
bandwidths. \autoref{fig:pareto-gpt2-small} shows the resulting design space
for GPT2-Small under three bandwidth tiers. \autoref{fig:software-time} shows that the CPU baseline takes 41.7s on GPT2-Small; this
differs from the time reported by zkGPT~\cite{zkgpt} because we use a different server and the BLS12-381 curve, whereas zkGPT uses BN254. We highlight three designs
around and below 200mm$^2$, roughly matching CPU-class die area. From 512 to 2048GB/s of available bandwidth, zkInf reaches 402$\times$, 762$\times$, and 1241$\times$ end-to-end speedup with designs C, B, and A.
Designs A, B, and C use 4, 1, and 1MB of captured SRAM, all with 256-entry windows.

Table~\ref{tab:area_power} shows the area and power of
design~A. In this 199mm$^2$ design, zkInf includes 32 MSM PEs, 16 SumCheck
PEs, 2 extension engines per SumCheck PE, 4 product lanes per SumCheck PE, and
$2^{8}$-scale modular-multiplication support in the Tree and Dot Prod unit.
The design targets 2TB/s HBM bandwidth.

\autoref{fig:area_latency_breakdown} shows the breakdown of area (left) and of end-to-end runtime (right). The proof system accounts for about 73\% of total runtime on
the CPU baseline and 60--66\% in hardware (designs C to A).
MSM-based commitment and opening account for the remaining runtime.
A potential direction for future work is to replace
elliptic curve commitments with lighter hash-based schemes based on Merkle trees
\cite{nocap, unizk}, enabling further end-to-end speedup.

\begin{table}[]
\centering
\caption{Area and power of design~A.}
\label{tab:area_power}
\resizebox{0.8\columnwidth}{!}{
\setlength{\tabcolsep}{1mm}{
\begin{tabular}{lrr}
\hline
                            & \textbf{Area (mm²)} & \textbf{Avg Power (W)} \\ \hline
SumCheck (16 PE) & 9.78               & 8.14                  \\
Tree and Dot Prod Unit            & 18.80               & 16.42                  \\
Inversion Unit              & 7.98                & 5.17                   \\
\textbf{Total Proof System} & \textbf{\textbf{36.56}}      & \textbf{29.74}         \\ \hline
MSM Unit                    & 82.67               & 43.83                  \\
SRAM (13.2MB)              & 11.69                & 1.20                   \\
Interconnect                & 9.35                & 4.54                   \\
HBM3 (2 PHYs)               & 59.20               & 19.27                  \\
\textbf{Total}              & \textbf{199.47}     & \textbf{98.58}        \\ \hline
\end{tabular}
}
}
\end{table}

\label{sec:e2e-scaling-anchor}%
\autoref{fig:speedup_on_steps_sweep_model} breaks the end-to-end speedup
into stages for eight LLMs (124M to 13B
parameters) and two CNNs, and the lower right of \autoref{fig:software-time} shows the proving time (models and method in \autoref{sec:methdology}); its upper-left panel splits the CPU time,
where MLE-table preparation takes 30--49\% of the proof-system time.
Design A keeps the end-to-end speedup above 1,000$\times$ for every model:
it
proves OPT-13B in 0.91s, against 23 minutes on the CPU. Matmul and commit and open
have the lowest stage speedups, and commit and open take 25--39\% of design A's time, so they set
the floor of the end-to-end line. The two CNNs run on the same three designs; their proofs have only GKR gate, combine, and commit-and-open stages (\autoref{subsec:model-to-circuit}).
Within each family the speedup line dips at GPT2-Large, GPT2-XL and OPT-13B, whose hidden sizes
are not powers of two (1280, 1600 and 5120): their weight matrices are padded to 2048, 2048 and 8192, which lowers the
Matmul speedup and explains part of the dip.
The GKR combine gains the most, thanks to zkInf's compiler, which exposes the sparsity of its table so that the SumCheck unit skips the zero slots; zkGPT's CPU prover has no such range information and scans the whole table.
The three designs are sized and picked on GPT2-Small; the largest models would favor more dot-product multipliers (\autoref{fig:proof_speedup_modmul_num}).

\subsection{Discussion: Inference and Prior Work}
\label{sec:discussion}

\autoref{tab:comp_other_table} puts zkInf next to prior systems: dedicated zkML provers and an ASIC for general ZK proving.
The comparison is rough, because the workloads differ:
zkPHIRE would require mapping an LLM proof to HyperPlonk, which to our knowledge has not been explored and may need more than the $2^{30}$ gates of its estimate.

Among LLM-oriented systems, zkLLM achieves strong performance on GPUs but
builds operator-specific protocols. In contrast, zkInf retains the more
general GKR-based structure,
which is more
extensible across model structures and proof-system variants. Earlier systems
such as zkML were developed before LLM workloads became the dominant target and
therefore emphasize more general neural-network acceleration, especially
CNN-like models.

\makeatletter\global\@topnum\z@\makeatother%
\begin{figure}[t!]
\centerline{\includegraphics[width=0.9\columnwidth]{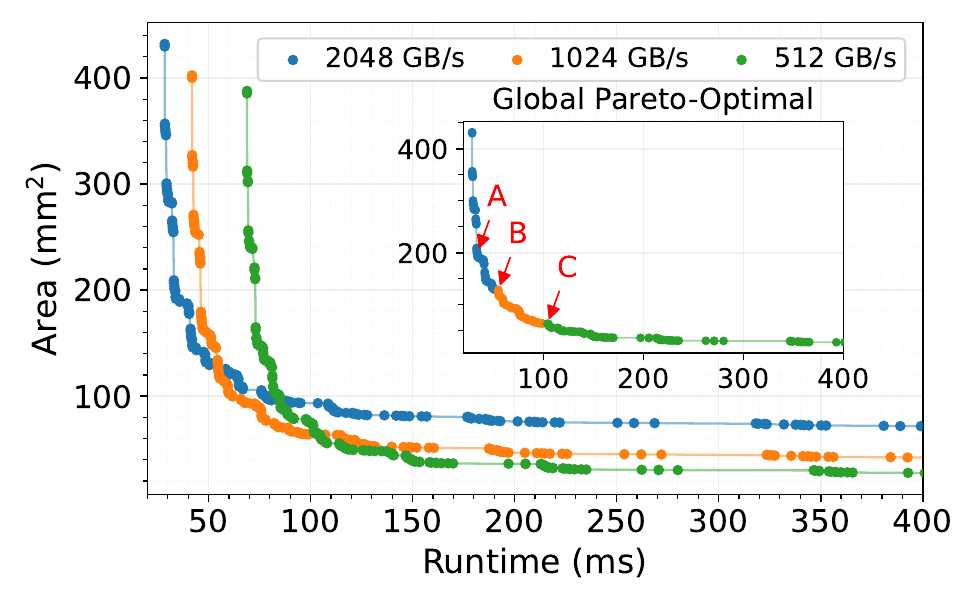}}
\caption{Pareto fronts of the zkInf design space for GPT2-Small; global front in the inset, where A--C mark the fastest design of each tier within 200mm$^2$.}
\label{fig:pareto-gpt2-small}
\end{figure}
Compared with these systems, zkInf reaches end-to-end proof generation within tens of
milliseconds on a CPU-scale chip. For reference, a 30-token GPT2-Small prefill takes about 5ms on one NVIDIA RTX~3090
(batch 1, median of 200 runs); zkInf's 33.6ms proof is about 7$\times$ that, whereas the CPU baseline needs 41.7s, more than
8{,}000$\times$ the inference time. At today's measured latency, proof generation is within one order of magnitude of inference. In this regime, a proof
becomes a plausible auditing feature that can be attached to inference requests with tolerable latency,
rather than an offline artifact.

\textbf{FPGA prototyping.} zkInf does not fit on a single FPGA: one BLS12-381 point-addition pipeline of our MSM PE already uses 74--94\% of the DSP engines of the largest Versal HBM FPGA~\cite{amd_versal_hbm} at about 300MHz, while the designs of \autoref{fig:pareto-gpt2-small} use 8 to 32 such pipelines at 1GHz. This is consistent with FPGA MSM accelerators such as CycloneMSM~\cite{aasaraai2022fpga}, which fits one curve adder per device.

\section{Related Work}

\subsection{ZKP Acceleration}

ZKP acceleration has seen a recent explosion, with several efforts targeting ASICs~\cite{priormsm, distmsm, cuzk, rezk, legozk, unizk, pipezk, szkp, zkspeed2025, zkphire, nocap} and GPUs \cite{batchzk, gzkp, cuzk, distmsm, pipeplonk, li2026megazk}. These efforts target the dominant cryptographic kernels of modern proof systems, namely MSMs, Number Theoretic Transforms (NTTs), and  SumCheck across general-purpose proof systems including Groth16 \cite{groth16}, Spartan \cite{spartan}, and HyperPlonk \cite{hyperplonk}.

\begin{table}[t]
\centering
\caption{Comparison to prior systems.
*zkPHIRE is not dedicated to ML; we report its runtime for $2^{30}$ gates.}
\label{tab:comp_other_table}
\rowcolors{2}{rowgray}{white}
\resizebox{1.0\columnwidth}{!}{%
\begin{tabular}{l|ccc|c|c}
\hline
                                                                       & \textbf{zkML} & \textbf{zkLLM}                                                 & \textbf{zkGPT}                                                & \textbf{zkPHIRE} & \textbf{zkInf}                                                \\ \hline
\textbf{Protocol}                                                      & Halo2         & \begin{tabular}[c]{@{}c@{}}Specialized, \\ Matmul\end{tabular} & \begin{tabular}[c]{@{}c@{}}GKR, Matmul, \\ Range\end{tabular} & HyperPlonk       & \begin{tabular}[c]{@{}c@{}}GKR, Matmul, \\ Range\end{tabular} \\
\textbf{\begin{tabular}[c]{@{}l@{}}Commit \\ Scheme\end{tabular}}      & KZG           & Hyrax                                                          & Hyrax                                                         & KZG              & Hyrax                                                         \\
\textbf{\begin{tabular}[c]{@{}l@{}}Model \\ Generalizable\end{tabular}} & High          & Specialized                                                    & High                                                          & -                & High                                                          \\
\textbf{\begin{tabular}[c]{@{}l@{}}Prover \\ time (s)\end{tabular}}    & 4026 \cite{zkgpt}          & 73.9 \cite{zkllm}                                                          & 41.7                                                          & 0.207*           & 0.034                                                         \\
\textbf{\begin{tabular}[c]{@{}l@{}}Proof \\ size (B)\end{tabular}}     & 7.8K          & 141K                                                           & 101K                                                          & 6.3K             & 101K                                                          \\
\textbf{Platform}                                                      & CPU           & GPU                                                            & CPU                                                           & ASIC             & ASIC                                                          \\
\textbf{\begin{tabular}[c]{@{}l@{}}Chip Area \\ (mm$^2$)\end{tabular}} & 296           & 826                                                            & 296                                                           & 294              & 199                                                           \\
\textbf{Power (W)}                                                     & 180           & 400                                                            & 180                                                           & 202              & 99                                                           \\ \hline
\end{tabular}
}
\end{table}
\textbf{PipeZK} \cite{pipezk} is the first Groth16 accelerator, and \textbf{SZKP} \cite{szkp} builds upon it by accelerating the full Groth16 protocol on-chip, including Sparse G2 MSMs, achieving a geomean speedup of $493\times$ over CPU. On FPGAs, \textbf{CycloneMSM}~\cite{aasaraai2022fpga} pipelines one BLS12-377 curve adder on a VU9P and computes a $2^{22}$-point MSM in 0.8s. In a different protocol family, \textbf{NoCap} \cite{nocap}, a vector-based processor, accelerates the Spartan protocol using Merkle-tree-based Orion \cite{orion} as its polynomial commitment scheme, achieving $41\times$ geomean speedup over PipeZK. \textbf{zkSpeed} \cite{zkspeed2025} is the first end-to-end accelerator to target HyperPlonk, with a geomean speedup of over $801\times$ over CPU. \textbf{zkPHIRE} \cite{zkphire} introduces a programmable SumCheck unit that supports arbitrary high-degree multilinear polynomials, and integrates it into a full-system  accelerator achieving $11.87\times$ geomean speedup over zkSpeed.

\subsection{ZKML Development}

Significant research has focused on applying ZKPs to machine learning inference at the protocol and systems level. These efforts include early work on verifiable computation and DNN verification \cite{safetynets, dizk, zkpot, veriml, ezdps, zkp_decision_trees}, and more specialized systems targeting CNN \cite{zkcnn, vcnn, pvcnn, mystique} and DNN inference \cite{zkml}. As Large Language Models (LLMs) have become widely deployed, recent work has applied ZKPs to verify LLM inference \cite{zkllm, zkgpt}.
\textbf{zkCNN} \cite{zkcnn} developed a specialized interactive proof protocol for convolutional layers based on the GKR protocol, achieving efficient proof generation on VGG-scale CNNs in under two minutes. This work demonstrated that specialized protocols are necessary for realistic zkML inference, and the subsequent ZKP systems for LLM proving build on ideas introduced in zkCNN.

\textbf{zkLLM} \cite{zkllm} is a specialized zero-knowledge proof system tailored for large language models. For models with 13 billion parameters, zkLLM generates a proof for the entire inference process in under 15 minutes using an efficient GPU implementation.
\textbf{zkGPT} \cite{zkgpt}, the target framework for zkInf, introduces a practical ZKP design specifically tailored for popular LLM architectures like GPT-2. It decomposes LLM proving into a set of well-defined protocol components, enabling proof generation for GPT-2 inference in under 25 seconds, 185$\times$ faster than \textbf{zkML} \cite{zkml}.
Industry is also turning to provable inference: Anthropic recently released \textbf{FlashProve}~\cite{flashprove}, which proves LLM inference on a GPU using a hash-based protocol and batched, after-the-fact proving; its protocol is not yet peer-reviewed. zkInf instead targets per-request proof latency for GKR-based provers with dedicated hardware.

\section{Conclusion}

This work presents zkInf, to our knowledge the first ASIC for accelerating ZKPs for ML inference. By co-designing our accelerator units with a compiler that optimizes GKR memory-access patterns, zkInf reduces off-chip $\eq$ reads by over 80\% and achieves
over 1,000$\times$
end-to-end proof generation speedup on a CPU-scale 199mm$^2$ chip. zkInf represents an important step in bringing verifiable ML inference to practical deployment.

\begin{acks}
We thank Wenjie Qu of the National University of Singapore for help with zkGPT, and Hong Wang, Intel Fellow, for helpful discussions.
This work was supported in part by the National Science Foundation under NSF CAREER Award 2340137, NSF Cryptolets Award 2450539, and NSF NeTS Award 2504400, and by gifts from DTCC, Google, and Amazon. Any opinions, findings, and conclusions or recommendations expressed in this material are those of the authors and do not necessarily reflect the views of the National Science Foundation or the other sponsors.
\end{acks}

\bibliographystyle{ACM-Reference-Format}
\bibliography{sample-ref}

\appendix

\end{document}